\documentclass[10pt]{article}
\usepackage{rbpreprint}
\usepackage{graphicx}
\usepackage{textcomp}
\usepackage{booktabs}
\usepackage{tabularx}
\usepackage{array}
\usepackage{amsmath,amssymb}
\usepackage{cite}
\usepackage[colorlinks=true,linkcolor=rblink,citecolor=rblink,urlcolor=rblink]{hyperref}
\usepackage{url}

\renewcommand{\arraystretch}{1.02}
\newcommand{\sat}{\operatorname{sat}}
\newcommand{\shift}{\mathbin{\gg}}
\newcommand{\vdd}{V_{\mathrm{DD}}}
\DeclareCaptionType[placement=!ht]{algorithm}[Algorithm]

\hypersetup{
  pdftitle={Vibe-Attention: A Silicon-Validated 28 nm Attention Chip Designed and Taped Out with AI Agents in Three Days},
  pdfauthor={Zhishuai Zhang, Zengchun Chen},
}

\title{Vibe-Attention: A Silicon-Validated 28\,nm Attention Chip Designed and Taped Out with AI Agents in Three Days}
\byline{Zhishuai Zhang$^{\ast}$,\quad Zengchun Chen\\[3pt]
  {\normalfont\small Tsinghua University\qquad $^{\ast}$Now with ETH Z\"urich}}
\abstracttext{%
This paper presents Vibe-Attention, an accelerator that computes one complete INT8 attention head, a building block of large language models. AI coding agents led the design under the supervision of two designers, from specification to tape-out in three days. The agents wrote the reference model, RTL and testbench, and carried out synthesis, placement and routing. Fabricated in 28\,nm CMOS, the chip occupies a core area of 0.31\,mm$^2$ and runs at up to 390\,MHz at 0.95\,V. Measurement results on an agent-designed test board match the reference model bit for bit on all 458,752 values from 14 input sets. A newer agent produced a redesign with the same arithmetic, SRAM and synthesized logic area that in simulation matches the silicon results, improves multiplier utilization from 28.3\% to 98.5\% and computes a head 13.91$\times$ faster at equal clock frequency. The RTL, reference model and recorded chip outputs are public.\looseness=-1 }
\metadata{Code and data}{\href{https://github.com/cascode-ai/vibe-attention-rtl}{github.com/cascode-ai/vibe-attention-rtl}}

\begin{document}
\maketitle

\begin{figure}[!ht]
\centering
\includegraphics[width=0.88\textwidth]{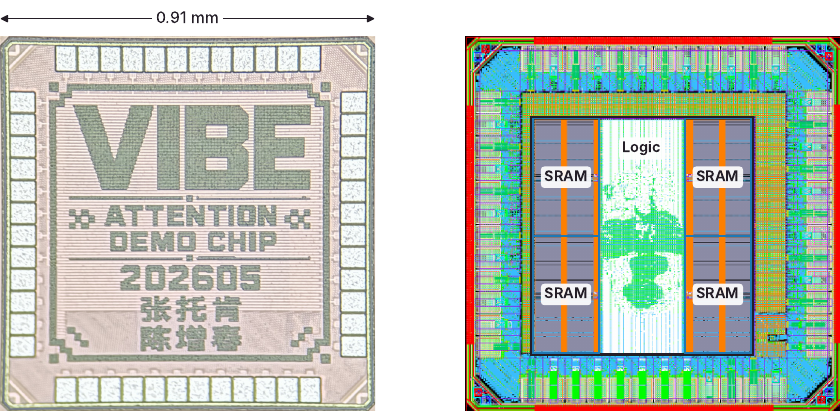}
\caption{The fabricated chip. Left, die micrograph. Right, layout at the same scale. Four 32\,KiB SRAMs flank the logic in a $540\times576\,\mu$m core.}
\label{fig:die_layout}
\end{figure}

\section{Introduction}
\label{sec:intro}
Under our supervision, AI coding agents led the design of Vibe-Attention, a standalone accelerator that implements a complete INT8 attention head for 64 tokens with 128 features each (Figure~\ref{fig:die_layout}). We defined the specifications, selected the architecture, and reviewed the design at each stage. The agents developed the numerical reference model, wrote and verified the RTL, and carried out synthesis, placement and routing. The chip was fabricated in 28\,nm CMOS. For silicon validation, we operated the laboratory equipment and worked with the agents to plan experiments and analyze the measurements.

One fixed-point reference model supplies the inputs and expected values for RTL simulation, for the fabricated chip and for a later redesign. The chip returns all three projections as well as the output, which exposes errors in intermediate stages.

Early work tested language models on single Verilog modules~\cite{liu2023verilogeval} and a small processor designed through conversation~\cite{blocklove2023chipchat}. Benchmarks from 2026 cover repository-level RTL~\cite{liu2026siliconbench}, AI accelerators~\cite{wang2026aichipbench}, RTL-to-GDS with commercial tools~\cite{deng2026rtl2gds} and specification to layout~\cite{yang2026icatlas}. Agents have taken a RISC-V CPU~\cite{verkor2026dc}, an inference accelerator~\cite{verkor2026dc2}, a transformer NPU array~\cite{dong2026npu} and mixed-signal blocks~\cite{yoshioka2026vibe} to FPGA or layout, and one processor to a community shuttle~\cite{hickey2026authority}. In silicon, an automatically generated CPU runs Linux and reaches 300\,MHz~\cite{cheng2023cpu}, small circuits written by language models match simulation~\cite{blocklove2024eval}, an agent-generated I/O ring works in a mixed-signal chip~\cite{zhang2026amsio}, and OpenAI used its models on parts of its inference chip~\cite{smith2026jalapeno}. Vibe-Attention is a complete accelerator with agent-written RTL that matches its reference model bit for bit in silicon. We also use its measured outputs to verify a redesign.

Section~\ref{sec:frontend} describes the architecture and its integer arithmetic. Section~\ref{sec:method} describes the design flow. Section~\ref{sec:silicon} presents the test system and the functional, MNIST, frequency and power results. Section~\ref{sec:evolution} uses the silicon data to verify a faster redesign at equal logic area. The fabricated chip is called \texttt{2605} and the redesign \texttt{2612}.\looseness=-1

\section{Architecture and Arithmetic}
\label{sec:frontend}
\begin{figure}[!ht]
\centering
\includegraphics[width=\textwidth]{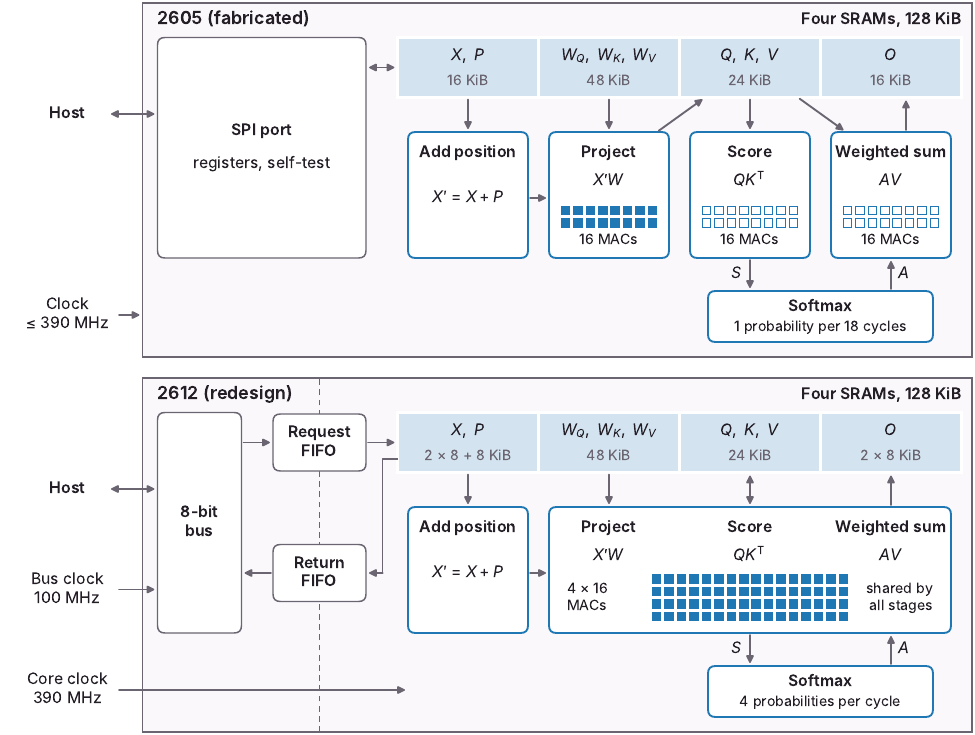}
\caption{Data paths of the fabricated chip \texttt{2605} (top) and the redesign \texttt{2612} of Section~\ref{sec:evolution} (bottom). Small squares are multipliers, filled when they work during projection. \texttt{2605} has 16 for each stage, and \texttt{2612} runs the three stages in turn on one array of 64. The 390\,MHz clock of \texttt{2612} is a design target.}
\label{fig:arch}
\end{figure}

The chip computes one attention head~\cite{vaswani2017attention} with 64 tokens and 128 features (Figure~\ref{fig:arch}, top). The host loads an INT8 input $X$ and positional embedding $P$, both $64\times128$, and three $128\times128$ INT8 weight matrices, 64\,KiB in total. The result is $O$, a $64\times128$ INT16 matrix for the next layer. The host can also read back the INT8 $Q$, $K$ and $V$ to check intermediate stages.

Let $\sat_b$ denote signed $b$-bit saturation and $\shift$ an arithmetic right shift. For $T\in\{Q,K,V\}$, token indices $i,j,k$ and score matrix $S$, both versions compute
\begin{align}
  X' &= \sat_8(X+P), & T &= \sat_8\big((X' W_T) \shift 7\big),\\
  S &= (QK^{\top}) \shift 9, & d_{ij} &= \min\!\left(15,\max_k S_{ik} - S_{ij}\right),\\
  A_{ij} &= \left\lfloor\frac{256\,L[d_{ij}]}{\sum_k L[d_{ik}]}\right\rfloor, &
  O &= \sat_{16}\big((AV) \shift 8\big),
\end{align}
with the exponential table $L=(255,199,155,121,94,73,57,44,34,27,21,16,13,10,8,6)$.

On \texttt{2605}, four $4096\times64$-bit SRAMs form two banks that together move 128 bits per cycle. Each multiply stage has 16 multiply-accumulate (MAC) units, and the stages operate sequentially. Scores and probabilities stay local to one row, which a sequential divider normalizes. One head needs $3\cdot64\cdot128^2+2\cdot64^2\cdot128=4{,}194{,}304$ MAC operations and takes 924,928 cycles. Throughput figures count each MAC as two operations.

The SPI port runs at up to one eighth of the core clock and returns each value as a sign-extended 32-bit word. It also reports the chip ID, the cycle count and the result of the built-in self-test.

\section{Design Flow with AI Agents}
\label{sec:method}
Table~\ref{tab:design} shows how the design work was divided. With four to eight concurrent sessions of GPT-5.5 and Claude Opus 4.7, this work took three days, at a prorated subscription cost of about \$50. The I/O ring was generated with a reusable flow based on AMS-IO-Agent~\cite{zhang2026amsio}.

\begin{table}[!ht]
\centering
\caption{Division of work from specification to tape-out.}
\label{tab:design}
\small
\setlength{\tabcolsep}{5pt}
\renewcommand{\arraystretch}{1.12}
\begin{tabularx}{\textwidth}{@{}l >{\raggedright\arraybackslash}X >{\raggedright\arraybackslash}X@{}}
\toprule
\textbf{Phase} & \textbf{Designers} & \textbf{Agents} \\
\midrule
Specification & Design targets, architecture, trade-offs & Fixed-point reference model \\
RTL and verification & Review & RTL, testbench, test vectors \\
Physical design & Reference scripts, floorplan review & Synthesis and routing scripts, 13 iterations \\
Chip assembly & Top-level power and clock wiring & 48-pad I/O ring, three revisions \\
\bottomrule
\end{tabularx}
\end{table}

\textbf{Reference model and RTL.} The agents first wrote the integer arithmetic of Section~\ref{sec:frontend} as a Python model, then the RTL and a testbench that reads the vectors generated by the model. The RTL matched all 32,768 values of $Q$, $K$, $V$ and $O$ for each of four input families, and fault injection exercised six self-test codes. On MNIST the integer arithmetic achieves about 85\% accuracy, compared with 86\% in floating point.

\textbf{Physical design.} Synthesis in 28\,nm CMOS at 0.90\,V and 100\,MHz gives 21,602 leaf cells, of which 6,355 are sequential. SRAM occupies $0.181\,\mathrm{mm}^2$ and logic $0.037\,\mathrm{mm}^2$ (90.8\,kGE). After routing, the worst hold slack is $+29$\,ps, and the setup slack at 0.90\,V and $125\,^\circ$C corresponds to 361\,MHz.

\section{Silicon Validation}
\label{sec:silicon}
\subsection{Division of work}
The agents planned the tests and wrote the test scripts, and the designers operated the bench and reviewed the data (Table~\ref{tab:test}). Testing took another three days, from soldering to the last measurement.

\begin{table}[!ht]
\centering
\caption{Division of work from packaging to characterization.}
\label{tab:test}
\small
\setlength{\tabcolsep}{5pt}
\renewcommand{\arraystretch}{1.12}
\begin{tabularx}{\textwidth}{@{}l >{\hsize=.76\hsize\raggedright\arraybackslash}X >{\hsize=1.24\hsize\raggedright\arraybackslash}X@{}}
\toprule
\textbf{Phase} & \textbf{Designers} & \textbf{Agents} \\
\midrule
Packaging & Review, submission for assembly & Pad data from GDS, pin assignment, bonding diagram \\
Board design & Review & Schematic and layout in KiCad \\
Board assembly & Soldering, multimeter checks & Soldering guide, checklist for the multimeter \\
Bench setup & Wiring, jumpers, instruments & Supply diagram, configuration steps \\
Characterization & Bench operation, data review & Test plan, measurement scripts, analysis \\
\bottomrule
\end{tabularx}
\end{table}

\subsection{Test system}
\begin{figure}[!ht]
\centering
\includegraphics[width=\textwidth]{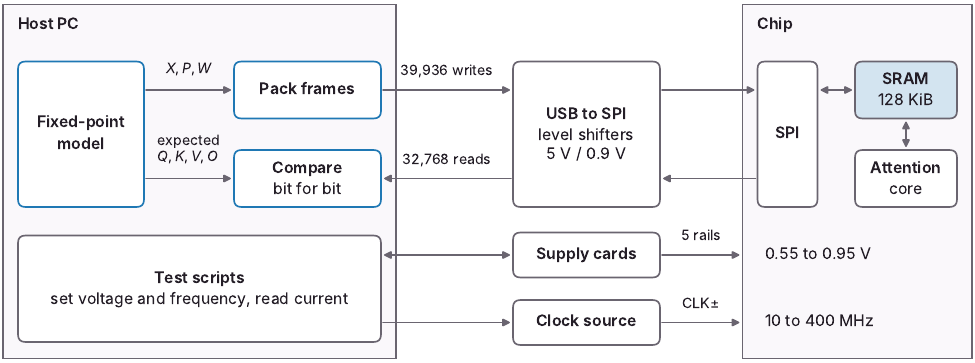}
\caption{Test system. The upper rows carry data between the reference model and the chip. The lower rows set the operating point and measure current.}
\label{fig:system}
\end{figure}

Figure~\ref{fig:system} shows the path of the data. The inputs are $X$, $P$ and the three weight matrices. The host packs them into 39,936 SPI write frames, which also clear the output area in SRAM. The chip then computes one head. The outputs are $Q$, $K$, $V$ and $O$, returned in 32,768 read frames, one per value. The reference model computes the same head from the same input files, and the host compares the two results bit for bit.

\begin{figure}[!ht]
\centering
\includegraphics[width=\textwidth]{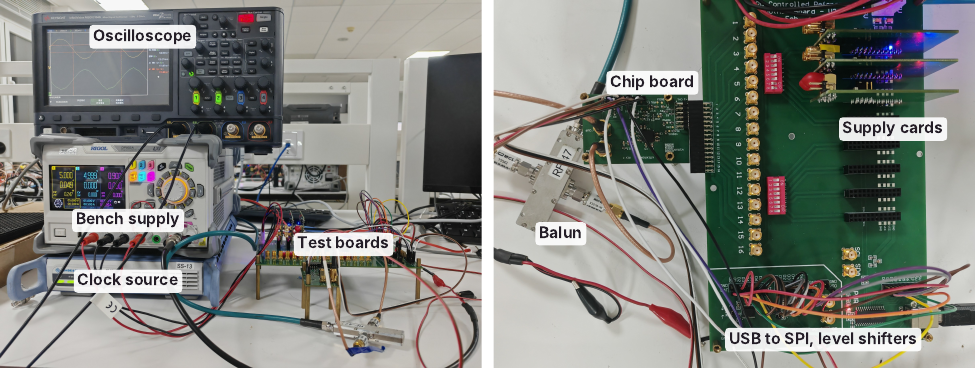}
\caption{Left, the bench. Right, the supply board with the chip board attached.}
\label{fig:bench}
\end{figure}

Figure~\ref{fig:bench} shows the hardware. The die is wire-bonded in a $6\times6$\,mm QFN-40 package on a two-layer board. A USB-to-SPI bridge and level shifters connect it to the host. Programmable supply cards drive five rails and report their currents. A signal generator and a balun provide the differential clock. We tested one chip at room temperature, and all voltages are regulator settings.

Every measurement uses the run in Algorithm~\ref{alg:run}. The cycle count is independent of the data, so a correct run always takes 924,928 cycles. The frequency sweep repeats the run over $\vdd$ and $f$, and power is recorded only at points that pass.

\begin{algorithm}
\caption{One test run at core supply $\vdd$ and clock frequency $f$.}
\label{alg:run}
\small
\renewcommand{\arraystretch}{1.1}
\begin{tabularx}{\textwidth}{@{}r@{\hspace{.8em}}X@{\hspace{1em}}l@{}}
\toprule
1 & Hold the chip in reset, set $\vdd$ and $f$, then release reset & \\
2 & Check the chip ID and configuration, and run the self-test & \\
3 & $(Q^\ast,K^\ast,V^\ast,O^\ast)\leftarrow\mathrm{Model}(X,P,W_Q,W_K,W_V)$ & \emph{expected values} \\
4 & Write $X,P,W_Q,W_K,W_V$ to SRAM & \emph{39,936 SPI frames} \\
5 & Send the start command and poll the status register until done & \emph{9.25\,ms at 100\,MHz} \\
6 & $N\leftarrow$ cycle counter & \\
7 & Read $Q,K,V,O$ from SRAM & \emph{32,768 SPI frames} \\
8 & \textbf{Pass} if $N=924{,}928$, no SPI error occurred and $(Q,K,V,O)=(Q^\ast,K^\ast,V^\ast,O^\ast)$ & \\
\bottomrule
\end{tabularx}
\end{algorithm}

\subsection{Functional results}
\begin{minipage}[t]{0.645\textwidth}
\vspace{0pt}
\setlength{\parskip}{6pt}
\textbf{Synthetic inputs.} The 14 input sets cover identity and saturation patterns and three seeds each of random, swept random, graded and text inputs. At 0.90\,V and 100\,MHz, all 458,752 values of $Q$, $K$, $V$ and $O$ match the RTL and the reference model bit for bit. In the model, flipping any one of the 128 bits of the exponential table changes at least one output value.

\textbf{MNIST.} The weights are trained offline on 5,000 of the 60,000 training images and loaded over SPI. The host scales each $28\times28$ image~\cite{lecun1998mnist} to a $64\times128$ INT8 input. The chip computes attention, and a linear classifier on the host reads $O$. The chip classifies 44 of the first 50 test images correctly. The reference model misclassifies the same six (Figure~\ref{fig:func}), and the chip matches it on all 1,638,400 values. One image was loaded a second time after an SPI transfer error.
\end{minipage}\hfill
\begin{minipage}[t]{0.32\textwidth}
  \vspace{0pt}
  \centering
  \captionsetup{type=figure}
  \includegraphics[width=\textwidth]{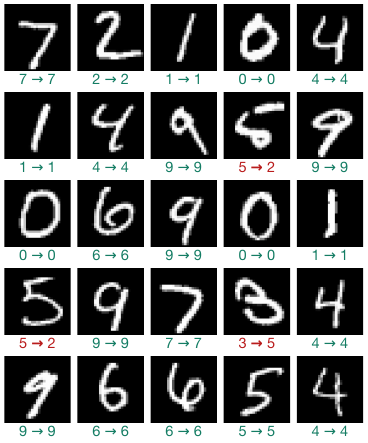}
  \caption{The first 25 digits, true label and prediction. Chip and model make the same errors (red).}
  \label{fig:func}
\end{minipage}

\subsection{Frequency and power}
\begin{figure}[!ht]
\centering
\includegraphics[width=\textwidth]{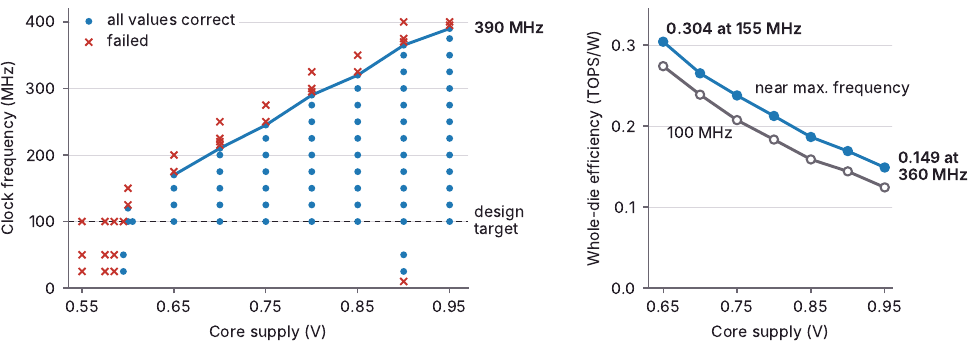}
\caption{Left, 99 operating points. The failure at 10\,MHz is an SPI check and all others are data mismatches. Right, whole-die efficiency. The 100\,MHz curve is measured directly, and the upper curve is calculated (see text).}
\label{fig:sweep}
\end{figure}

\textbf{Maximum frequency.} At each supply the clock rises in 25\,MHz steps until the run fails, and 5\,MHz steps then locate the limit. The chip passes at 390\,MHz at 0.95\,V and fails at 395\,MHz (Figure~\ref{fig:sweep}). At 0.90\,V, two sweeps reach 360 and 365\,MHz. Post-route timing gives 361\,MHz at the slow corner and 125\,$^{\circ}$C. At 0.65\,V the chip reaches 170\,MHz.

\textbf{Power.} At 0.90\,V and 100\,MHz the core draws 5.81\,mW while computing, 6\% above the post-route estimate of 5.48\,mW. All five rails together draw 6.31\,mW, or $58.4\,\mu$J per head. The core still draws 4.36\,mW when idle, against 0.64\,mW with the clock off, because none of its registers are clock-gated.

\textbf{Efficiency.} Whole-die efficiency peaks at 0.304\,TOPS/W at 0.65\,V and 155\,MHz ($27.6\,\mu$J per head). At 0.95\,V and 360\,MHz the chip delivers 3.27\,GOPS at 0.149\,TOPS/W. At its maximum of 390\,MHz it delivers 3.54\,GOPS. Near the maximum frequency the computation is too short for the supply cards to sample, so active power there is calculated as the measured idle power plus the net energy per cycle measured at 100\,MHz. At 0.90\,V the 100\,MHz readings repeat within about 3\%, and the energy per cycle at 0.95\,V agrees with $V^2$ scaling to about 3\%.

\section{Redesign at Equal Logic Area}
\label{sec:evolution}
Starting from the \texttt{2605} RTL, GPT-6.3 Astra in Codex redesigned the accelerator for higher speed with the same arithmetic, SRAM and logic area. The result, \texttt{2612} (Figure~\ref{fig:arch}, bottom), took several rounds of under an hour each and computes a head 13.91$\times$ faster at equal clock frequency (Table~\ref{tab:redesign}). To compare area, we synthesized both complete digital designs, including host interface and self-test, to the Nangate45 typical library with Yosys and ABC. Both use the same clock-gating rule and exclude the same four SRAM macros. The redesign is 0.16\% smaller. The fabricated chip uses a 28\,nm library and has no clock gating.

\begin{table}[!ht]
\centering
\caption{The fabricated chip and the redesign. Cycles with transfers run from the $X$ command to the last byte of $O$ in pin-level simulation, with $P$ and weights resident and equal core clocks. SPI runs at one eighth of the core clock and the parallel bus at the core clock.}
\label{tab:redesign}
\small
\setlength{\tabcolsep}{5pt}
\renewcommand{\arraystretch}{1.12}
\begin{tabularx}{\textwidth}{@{}X r r r@{}}
\toprule
 & \textbf{\texttt{2605}} & \textbf{\texttt{2612}} & \textbf{Change} \\
\midrule
Core cycles per head & 924,928 & 66,511 & 13.91$\times$ fewer \\
Cycles per head with transfers & 7,351,820 & 83,935 & 87.6$\times$ fewer \\
Peak MACs per cycle & 16 & 64 & 4$\times$ \\
MAC utilization & 28.34\% & 98.53\% & 3.48$\times$ \\
128-bit SRAM accesses by the core, per head & 266,240 & 84,252 & 3.16$\times$ fewer \\
Mapped logic area ($\mu\mathrm{m}^2$) & 81,068 & 80,937 & $-$0.16\% \\
SystemVerilog lines, without comments, assertions and SRAM model & 2,414 & 932 & 2.59$\times$ fewer \\
\bottomrule
\end{tabularx}
\end{table}

\textbf{Shared multiplier array.} On \texttt{2605}, projection, scoring and weighted summation run in turn on separate sets of 16 multipliers, so only one set is active at a time. On \texttt{2612}, all three stages share one $4\times16$ array. The four rows use the same 128-bit operand from SRAM, so each read feeds 64 multipliers.

\textbf{Pipelined softmax.} The divider on \texttt{2605} produces one probability every 18 cycles, and the weighted sum waits for the whole row. \texttt{2612} first reduces the 64 scores of each row to the four-bit differences $d_{ij}$, two per row and cycle. Row sums $\sum_k L[d_{ik}]$ range from 633 to 16,320, so each probability fits in seven bits, and a pipelined divider delivers one exact quotient per row and cycle to the multipliers. The weighted sum passes over the 64 tokens eight times, once per 16 features of $V$. Each pass recomputes the probabilities, so only the four-bit differences are stored.

\textbf{Reduced switching activity.} \texttt{2612} stores the sum of $X$ and $P$ in the output page reserved for the current head, so later projection blocks read one word instead of two. Each multiplier row keeps 16 dot products in flight in a chain of 16 registers. The 14 middle registers advance two at a time instead of simultaneously, which cuts partial-sum bit flips by 75.6\% over the 14 input sets. The divider holds its result when adjacent differences are equal and starts 38.3\% less often.

\textbf{Speedup breakdown.} The three projections take 49,327 cycles, scoring 8,320, the differences and row sums 528, and the weighted sum 8,336. Of these 66,511 cycles, 65,536 start 64 MACs each. The fourfold parallelism and the higher utilization together give the 13.91$\times$ speedup.

\textbf{Parallel interface.} An 8-bit parallel bus with its own clock replaces SPI, and asynchronous FIFOs connect it to the core. SRAM holds two pages each of $X$ and $O$, so transfers overlap with computation. Since $V$ is INT8 and the probabilities of a row sum to at most 256, every output fits in eight bits and takes one bus cycle. With the bus at the core clock, a head including transfers takes 83,935 cycles instead of 7,351,820, or 87.6$\times$ fewer (Table~\ref{tab:redesign}). In simulation, a 100\,MHz bus and a 390\,MHz core sustain 5,864 heads per second.

\textbf{Verification.} In simulation, all 458,752 values from the 14 input sets match the outputs recorded from the chip. The redesign also matches the reference model on all 50 MNIST images. Separate tests check the divider for all 16 table entries against every integer denominator from 633 to 16,320, and the interface at 121 combinations of clock phase and core frequency from 300 to 390\,MHz.

\section{Conclusion}
\label{sec:conclusion}
AI coding agents led the design of Vibe-Attention from specification to tape-out in three days, with two designers setting the targets and reviewing the work. Fabricated in 28\,nm CMOS, the chip matches its reference model on all 2,097,152 recorded values from synthetic and MNIST inputs, runs at up to 390\,MHz at 0.95\,V and reaches a peak efficiency of 0.304\,TOPS/W at 0.65\,V. A redesign by a newer agent matches the recorded outputs in simulation and computes a head $13.91\times$ faster at equal clock frequency and logic area. The RTL and testbenches of both versions, the reference model and recorded chip outputs are public.\looseness=-1

\section*{Acknowledgments}
We thank Prof.~Nan Sun (Department of Electronic Engineering, Tsinghua University) for funding the tape-out, packaging and testing, and Prof.~Jie Lu (School of Integrated Circuits, Tsinghua University) for providing the MPW slot and guidance on GDS submission.

\end{document}